\documentclass[12pt]{article}

\usepackage{newtxtext,newtxmath}
\usepackage{graphicx}
\usepackage{caption}

\usepackage{soul}
\usepackage[letterpaper,margin=1in]{geometry}

\renewenvironment{abstract}
	{\quotation}
	{\endquotation}

\date{}

\usepackage[numbers,super,sort&compress]{natbib}

\usepackage{url}

\def\nattitle{
	Ultrafast holographic photoelectron spectroscopy for molecular tunneling ionization
}
\title{\bfseries \boldmath \nattitle}

\newcommand{\LSAAuthorBlock}{
    \begin{minipage}{0.96\textwidth}
    \centering
    \setlength{\parindent}{0pt}
    \setlength{\parskip}{0pt}
    \linespread{1.15}\selectfont

    {\large
    Miao Yu$^{1\dagger}$,
    Yang Li$^{2\dagger\ast}$,
    Liding Li$^{1\dagger}$,
    Mingrui He$^{3}$,
    Jia Tan$^{4}$,\\
    Qingbin Zhang$^{1}$,
    Min Li$^{1\ast}$,
    Peixiang Lu$^{1,5\ast}$,
    Yueming Zhou$^{1,5\ast}$
    \par}

    \vspace{8pt}

    \small

    $^{1}$School of Physics and Wuhan National Laboratory
    for Optoelectronics, Huazhong University of Science
    and Technology, Wuhan, Hubei 430074, China.
    \par\vspace{3pt}

    $^{2}$Key Laboratory for Laser Plasmas
    (Ministry of Education) and School of Physics and
    Astronomy, Shanghai Jiao Tong University,
    Shanghai 200240, China.
    \par\vspace{3pt}

    $^{3}$Department of Basic Courses,
    Naval University of Engineering,
    Wuhan, Hubei 430033, China.
    \par\vspace{3pt}

    $^{4}$School of Physical Science and Technology,
    Suzhou University of Science and Technology,
    Suzhou, Jiangsu 215009, China.
    \par\vspace{3pt}

    $^{5}$Hubei Optical Fundamental Research Center,
    Wuhan, Hubei 430074, China.
    \par

    \vspace{6pt}

    $^{\dagger}$These authors contributed equally to this work.
    \par

    \vspace{8pt}

    \raggedright
    \footnotesize

    \textbf{$^{\ast}$Corresponding authors:}\par

    Yang Li: liyang22@sjtu.edu.cn; \par

    Min Li: mli@hust.edu.cn; \par

    Peixiang Lu: lupeixiang@hust.edu.cn; \par

    Yueming Zhou: zhouymhust@hust.edu.cn; \par

    \vspace{5pt}

    \textbf{Email addresses of other authors:}\par

    Miao Yu: miaoyu817@hust.edu.cn;
    Liding Li: d202480031@hust.edu.cn;\par

    Mingrui He: hmr\_emma@163.com;
    Jia Tan: jiatansust@163.com;\par

    Qingbin Zhang: zhangqingbin@hust.edu.cn.

    \end{minipage}
}

\author{\LSAAuthorBlock}

\begin{document} 

\maketitle

\clearpage


\begin{abstract} 
Tunneling ionization releases electron wavepackets that encode structural and dynamical information of atoms and molecules. A comprehensive characterization of the tunneling wavepackets is essential for understanding electron dynamics across a wide range of ultrafast processes. Conventional photoelectron spectroscopies predominantly measure intensity profiles and generally do not access their phase. Here, we demonstrate an ultrafast holographic photoelectron spectroscopy technique to characterize the phase distributions. We identify a transverse offset in the wavepacket launch position for aligned nitrogen molecules with picometer precision, providing unprecedented insight into tunneling dynamics. Our advanced multichannel theoretical calculations reproduce the previous experimental data and, importantly, reveal that this transverse offset serves as a sensitive probe of multi-orbital contributions. Our work provides new insight into multi-orbital effects in strong-field molecular tunneling ionization and offers a general framework to reconstruct the phase of the tunneling electron wavepacket, which is applicable to more complex molecules.

\end{abstract}


\section*{Introduction}

\noindent

In intense laser fields, electrons can escape from atoms and molecules by tunneling through the Coulomb barrier, a process central to attosecond science. Such laser-induced tunneling initiates a variety of ultrafast phenomena, including high harmonic generation~\cite{JOSAB1987HHG,JPB1988HHG}, laser-induced electron diffraction~\cite{Blaga2012-qw,Science2016LIED}, non-sequential multiple ionization~\cite{RMP2012DI,ZhouPRA2010DI}, and ultrafast charge migration~\cite{Science2015migration,He2022-NC}. The electron wavepacket released by tunneling carries rich information about the initial bound-state orbitals, the laser-driven ionization dynamics, and subsequent electron propagation and scattering processes. Conventional photoelectron spectroscopies, however, mainly focus on intensity distributions~\cite{Science2008,Holmegaard2010-NP} and treat the tunneling wavepacket as effectively “phase-blind”. Without accessing the phase, crucial temporal and structural information about the formation and evolution of the electron wavepacket remains hidden~\cite{Figueira2020}. 


Theoretical models such as the strong-field approximation often assume a uniform phase front for the tunneling wavepacket. However, recent phase-sensitive measurements and refined theories have revealed that the tunneling wavepacket inherits and retains subtle system-sensitive features, including the imprint of the molecular potential~\cite{PRA2010intracycle}, orbital symmetry~\cite{PRL2012intracycle,KangH2020intracycle}, and under-barrier ionization dynamics~\cite{Menghan2021NP,NP2022subbarrier,Klaiber2024-nb}. In molecules, multiple orbitals may contribute to the ionization~\cite{Science2008HHG,Smirnova2009,science2012,sciadv2018}, and molecular alignment relative to the laser polarization can shape the tunneling wavepacket. These effects potentially introduce nontrivial phase structures that are intrinsically linked to molecular geometry and orbital structure~\cite{Holography-Meckel2014}. While interferometric approaches have successfully recovered phase differences between wavepackets released at different times~\cite{PRA2010intracycle,PRL2012intracycle,KangH2020intracycle,Menghan2021NP,PRL2005intra}, the internal phase structure of a single tunneling wavepacket remains elusive. Unlocking this phase distribution would provide direct access to the molecular structure and tunneling dynamics.

Among the available interferometric techniques, near-forward rescattering photoelectron holography offers a powerful route to this goal~\cite{Michael-Spanner_2004,Holography-Huisman2011,Holography-Porat2018}. In tunneling ionization, the released electron wavepacket can be driven back to the parent ion and split into two parts, one rescattered and one unscattered, that interfere to form holograms in the photoelectron momentum distributions (PMDs), analogous to conventional optical and photoelectron holography~\cite{Gabor1948-gw,Lichte_2008}. Because both components originate from the same initial tunneling wavepacket, the resulting hologram encodes the phase distribution directly. These holograms are remarkably robust and have been observed for a wide range of targets and laser conditions~\cite{Holography-Huisman2011,PRA2011Holography,PRL2012holography,Holography-Meckel2014,PRA2015twocolor,Holography-Porat2018,Walt2017NC,PRA2021Bucksbaum,Han2025,z4xn-m554,Khurelbaatar2024}. 


In this work, we combine experiment \cite{Holography-Meckel2014} and theory to elucidate the origin and significance of the tunneling electron’s phase structure in aligned N$_2$ molecules using near-forward rescattering photoelectron holography. By analyzing alignment-dependent shifts of holographic interference fringes with adiabatic theory~\cite{PRA2012Adiabatic,Holography-Zhou2016}, we show that these shifts originate from a transverse offset at the tunneling exit. This offset, which we extract from the experimental measurement at picometer scales, imprints an alignment-dependent phase that is sensitive to the electronic structure and multi-orbital contributions. Full-dimensional \textit{ab initio} simulations corroborate this interpretation and highlight the role of multiple orbitals. Our phase-sensitive analysis allows for interpreting photoelectron holography and for identifying multiorbital contributions in strong-field molecular tunneling ionization.

\section*{Results}

\subsection*{Photoelectron holography in strong-field tunneling ionization}

\begin{figure}[h]
	\centering
	\includegraphics[width=1\textwidth]{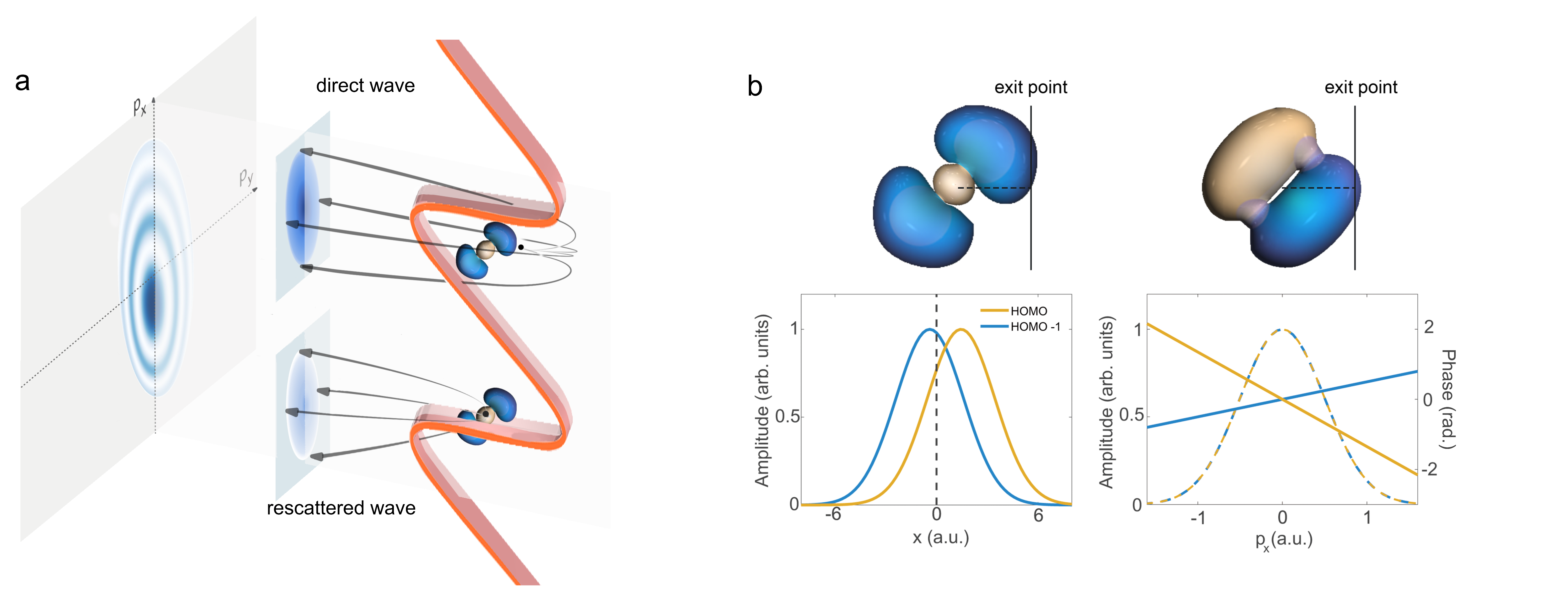} 
	\caption{{\bf Sketch of the holographic photoelectron spectroscopy in strong-field tunneling ionization. a}, An infrared field, polarized along the z-axis and propagating along the y-axis, ionizes N$_2$ molecule. The interference between the direct and rescattered photoelectron wavepackets produces a ring-like interferogram in the plane perpendicular to the polarization direction. The center of this interferogram is shifted away from the coordinate center if there is a nonzero transverse offset between the direct and rescattering electron wavepackets. {\bf b}, The Fourier transform of the electronic wavefunction from position space to momentum space. Cuts through the densities of the HOMO and HOMO-1 at the longitudinal tunneling exit $I_p/|E|$ are indicated by the yellow and blue solid lines, respectively. The transverse momentum distributions, obtained through Fourier transformation of the wavefunction cuts, are illustrated on the right side. The solid and dashed curves represent the phase (right axis) and the amplitude (left axis) of the wavefunction in momentum space, respectively.
}
	\label{fig:figure1} 
\end{figure}

The principle of holographic photoelectron spectroscopy in strong-field tunneling ionization is illustrated in Fig.~\ref{fig:figure1}. Tunneling ionization of atoms or molecules liberates an electron wavepacket. This electron wavepacket can reach the detector directly or be pulled back to the parent ion, where it undergoes scattering, producing a rescattered electron wavepacket. The rescattering electron can be approximated as a spherical wave originating from the scattering center of the parent ion, while the direct electron wavepacket can be considered as the point-like source located at the tunneling exit [Fig.~\ref{fig:figure1}(a)]. The interference between the direct and the rescattering electron wavepackets gives rise to the holographic fringes in the measured PMD. This holographic interference can be conceptually modeled as the two-center interference of the electron wavepacket. Depending on the alignment angle and/or shape of the molecular orbital, the tunneling exit has a nonzero transverse offset with respect to the molecular scattering center [Fig.~\ref{fig:figure1}(b)]. Mathematically, an offset in the position space corresponds to a linear phase distribution of the tunneling electron wavepacket in the momentum space [Fig.~\ref{fig:figure1}(b)]. This phase distribution results in asymmetric interference fringes with respect to the laser polarization direction [Fig.~\ref{fig:figure1}(a)], from which the phase distribution of the tunneling electron wavepacket is retrievable. In contrast to conventional holography, where the scattering wave delivers information about the targets and is reconstructed from the hologram, our scheme employs the scattering wave as a reference. This enables the retrieval of the phase structure of the direct electron wavepacket, which encodes rich information about the electronic structure of the molecules and the dynamics of tunneling.

\subsection*{The asymmetric photoelectron hologram}

\begin{figure} 
	\centering
	\includegraphics[width=1\textwidth]{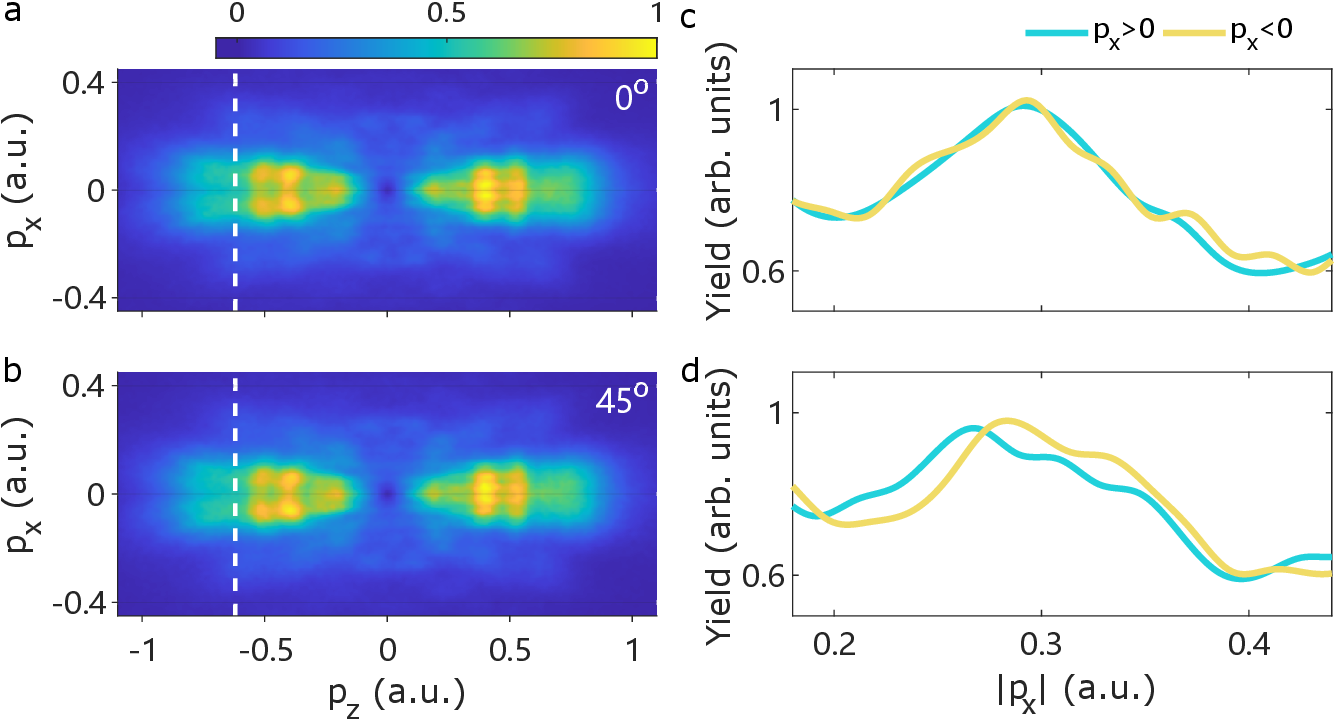} 
	\caption{{\bf{Experimentally measured PMDs. a}}, Normalized PMD (color scale, arb. units) for tunneling ionization of $\rm N_2$ by the linearly polarized laser field, where the molecule is aligned parallel to the polarization direction of the field (along z axis). The wavelength, duration, and peak intensity of the laser field are 800 nm, 40 fs, and $1.3 \times 10^{14}~\mathrm{W\,cm^{-2}}$, respectively. {\bf c}, Transverse momentum distributions at the cut $p_z = -0.62$ a.u. (indicated by the white dashed line in {\bf a}). The blue and yellow solid lines represent the results for $p_x >0$ and $p_x <0$, respectively. {\bf{b, d}}, Same as {\bf a,c} for the alignment angle of $45^\circ$ with respect to the laser polarization direction.}
	\label{fig:figure2} 
\end{figure}

We take the experimental data of the alignment-dependent photoelectron momentum distribution of the nitrogen molecule from Ref.~\cite{Holography-Meckel2014}. In that experiment, the supersonically cooled gas jet of N$_2$ molecules is first aligned with a linearly polarized pulse and then is ionized by the probe pulse polarized along the $z$-axis where the wavelength, pulse duration, and laser intensity are 800 nm, 40 fs, and $I_0=1.3 \times 10^{14}~\mathrm{W\,cm^{-2}}$, respectively (see Methods). Figures~\ref{fig:figure2}a and~\ref{fig:figure2}b show the experimental PMDs in the $z-x$ plane for tunneling ionization of N$_2$ aligned at $\theta=0^\circ$ and $45^\circ$, respectively. The nearly horizontal fringes are the holographic pattern originating from the interference between the direct and the near-forward rescattering electrons. For the alignment $\theta=0^\circ$, the interference fringes are symmetric with respect to $p_x=0$, while it is asymmetric for the alignment $\theta=45^\circ$. This behavior is demonstrated in Figs.~\ref{fig:figure2}c and~\ref{fig:figure2}d, which present the transverse momentum distributions at the cut $p_z=-0.62$ a.u. (see Supplementary Note 1 for the corresponding distributions at other values of $p_z$). The results indicate that the interference fringes in the regions $p_x >0$ and $p_x<0$ overlap for $\theta=0^\circ$ within the experimental uncertainty, while a pronounced shift is observed for $\theta=45^\circ$.

To understand the shift of the interference fringes, we employ the state-of-the-art hybrid anti-symmetrized coupled channels (haCC) method \cite{Hacc-Armin2015,Hacc-Armin2024} to calculate the fully differential photoelectron spectra of N$_2$ in the 800 nm laser field with the intensity of $1.5\times 10^{14}~\mathrm{W\,cm^{-2}}$ (see Methods). It is important to recognize that multiple molecular orbitals are likely to be ionized due to their small energy gap (typically on the order of a few eV). Consequently, the resulting photoelectron spectra are from the superimposed contributions of different orbitals. The haCC method integrates quantum chemical few-body electronic structure with strong-field dynamics by solving the time-dependent Schr\"{o}dinger equation (TDSE) using a fully anti-symmetrized basis, which includes multiple-electron states from quantum chemistry alongside a one-electron numerical basis. The photoelectron spectra are extracted via the time-dependent surface flux (tSURFF) method~\cite{scrinzi2022trecx,tao2012photo}. Two ionic channels are considered: the ground state ${\rm X^2} \Sigma_g^+$ and the first excited state ${\rm A^2} \Pi_u$ of N$_2^+$, accounting for electron removal from the highest occupied molecular orbital (HOMO) and HOMO-1. Contributions from deeper orbitals are neglected.

\begin{figure} 
	\centering
	\includegraphics[width=1\textwidth]{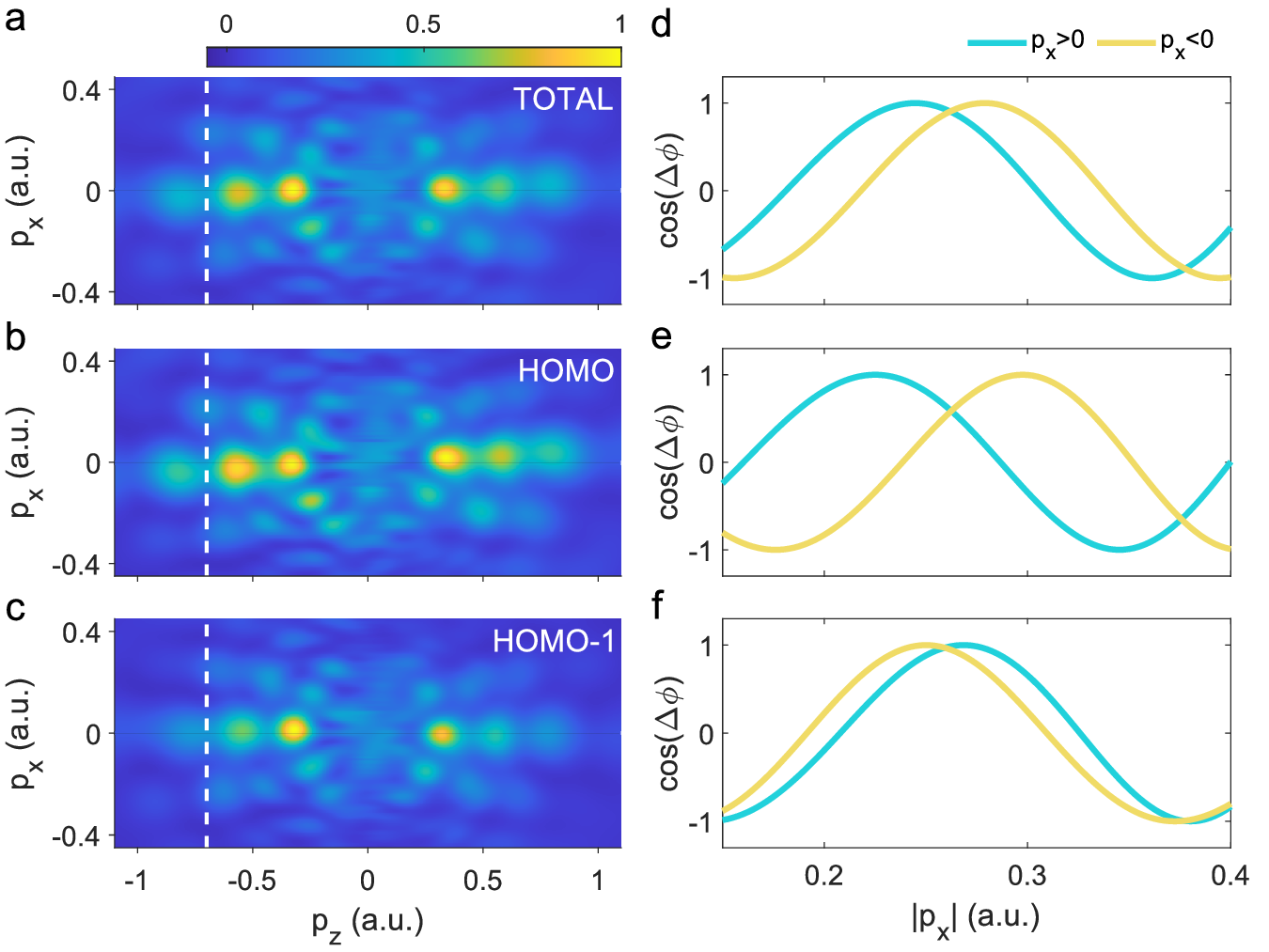} 
	\caption{{\bf PMDs from the haCC calculations. a,b,c}, Normalized PMDs (color scale, arb. units) for tunneling ionization of $\rm N_2$, where the molecule is aligned  $45^\circ$ with respect to the laser polarization direction. The wavelength, pulse duration and intensity of the laser field are 800 nm, 10 optical cycles and $1.5\times 10^{14}~\mathrm{W\,cm^{-2}}$, respectively. {\bf d,e,f} The interference terms $\cos (\Delta \phi)$ extracted from the photoelectron transverse momentum distributions at the cut $p_z = -0.7$ a.u. (as indicated by the white dashed-lines in {\bf a,b,c}). The blue and yellow solid lines represent the results for $p_x > 0$ and $p_x <0$, respectively. The upper row shows the results including both contributions from HOMO and HOMO-1 of $\rm N_2$. The middle and bottom rows show the results from HOMO and HOMO-1, respectively. 
}
	\label{fig:figure3} 
\end{figure}

Figures~\ref{fig:figure3}a-\ref{fig:figure3}c present the total and ionic-state-resolved PMDs of N$_2$ molecules at the alignment $\theta=45^\circ$. The asymmetries with respect to $p_x=0$ are visible, and the degree, as well as the sign of the asymmetry, depends on molecular orbitals. To show these features more clearly, we extract the interference terms $\cos(\Delta \phi)$ from the transverse momentum distributions~\cite{Holography-Zhou2016} at the cut $p_z=-0.7$ a.u., and the results are shown in Figs.~\ref{fig:figure3}d-\ref{fig:figure3}f. Similar to the experimental results in Fig.~\ref{fig:figure2}d, the interference fringes in the total orbital contribution for the region $p_x<0$ exhibit a rightward shift compared to those in the region $p_x>0$. For HOMO, the shift is significantly larger, while for the HOMO-1 spectrum, the fringes shift in the opposite direction.

\subsection*{Origin of the asymmetric hologram}

The positions of holographic interference fringes are determined by the phase difference between the direct and rescattering electron wavepackets. According to the adiabatic theory, the phase difference is written as~\cite{PRA2012Adiabatic,Holography-Zhou2016}(see Supplementary Note 2) 
\begin{equation}\label{phase}
\Delta \phi(p_x;p_z)=\textstyle{\frac{1}{2}}p_{x}^2(t_{r}-t_{i})+\alpha+[\beta(0;t_{i})-\beta(p_x;t_{i})].
\end{equation}
Here, $p_x$ and $p_z$ are the transverse and longitudinal momentum, respectively. $t_i$ and $t_r$ are the tunneling ionization time and rescattering time, respectively. The phase difference $\Delta \phi (p_x;p_z)$ comprises three terms, all of which have transparent physical meanings. The first term represents the phase difference between the direct and rescattering electrons, which is accumulated during propagation in the laser field from the tunneling time $t_i$ to the rescattering time $t_r$. The second term $\alpha$ is the phase of the scattering amplitude, representing the phase accumulated during the rescattering process. These two terms are symmetric with respect to $p_x=0$. The third term originates from the initial phase of the transverse momentum distribution amplitude in the tunneling ionization process. The direct and rescattering tunneling electrons are ionized with different initial transverse momenta $p_x$ and 0. In the plane-wave approximation one would have $\beta(0;t_{i})=\beta(p_x;t_{i})$, so that the third term disappears. In contrast, for molecules the transverse momentum distribution amplitude of the tunneling electron wavepacket deviates from the plane wave and carries a phase distribution. This phase distribution is relevant for the asymmetric holographic fringes in Figs.~\ref{fig:figure2} and~\ref{fig:figure3}.

\begin{figure}
	\centering
	\includegraphics[width=1\textwidth]{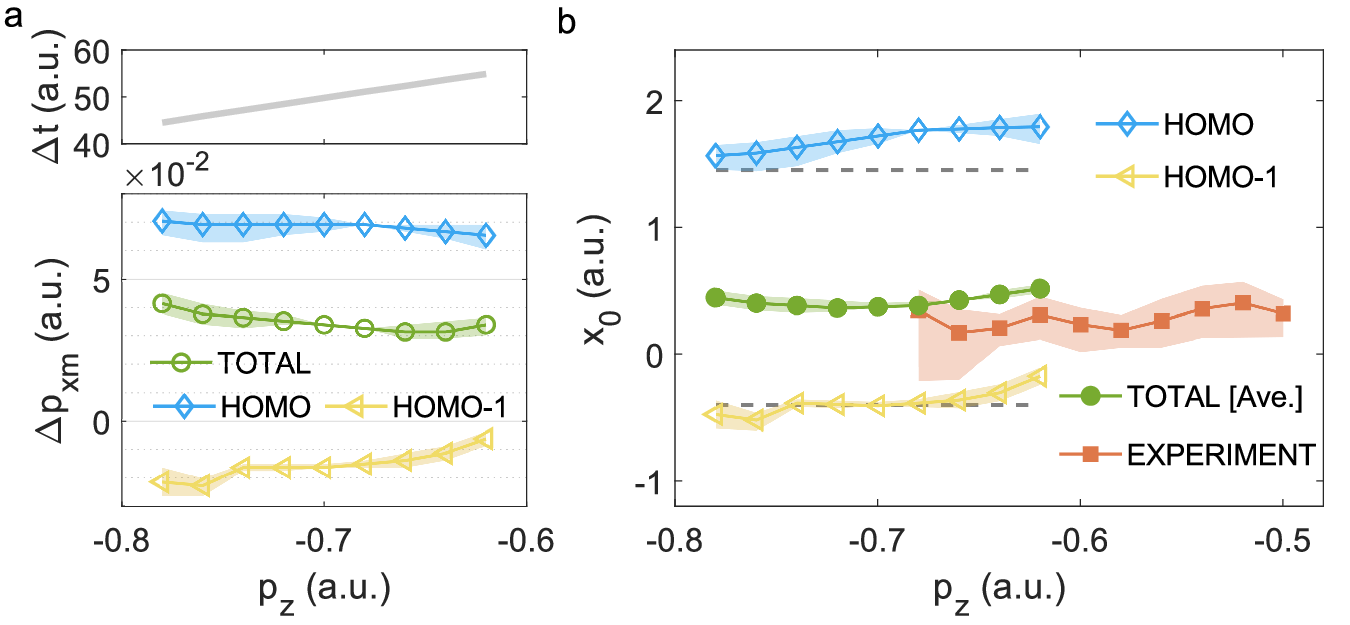} 
	\caption{{\bf The transverse offset $\bf x_0$ of tunneling exit at the alignment angle $\theta=45^\circ$.} The offset $x_0$ for tunneling ionization of $\rm N_2$ is extracted over a substantial range of $p_z$. {\bf a}, The excursion time $\Delta t$ (the upper panel), and the transverse shifts $\Delta p_{xm}$ between the holographic fringes at $p_x>0$ and $p_x<0$ (the lower panel). {\bf b}, The transverse offset $x_0$ of tunneling exit. The results extracted from the HOMO and HOMO-1 are displayed as open diamonds and triangles, respectively. For comparison, the transverse offset for the maximum of the wavefunctions of the HOMO and HOMO-1 orbitals at the longitude exit point is shown by the gray dashed lines, which are $x_0=1.45$ a.u. and $x_0=-0.45$ a.u., respectively. The solid circles represent the extracted offset from the total contributions and with the angular distribution of the aligned molecule considered. The experimental results are shown by the solid squares. Note that the ranges of $p_z$ shown here for the experimental and theoretical data are a little different. This is because the momentum ranges enable us to analyze the holographic fringes is somewhat different in the theoretical and experimental data (see Supplementary Note 3 for details). Shaded areas represent the interval for 95\% confidence level in determining the shifts $\Delta p_{xm}$.
    }
	\label{fig:figure4} 
\end{figure}

The origin of this phase in the transverse momentum distribution amplitude is traced back to the asymmetric wavefunction of the molecular orbital. For aligned N$_2$ with $\theta \neq 0^\circ$ or 90$^\circ$, the wavefunction is asymmetric with respect to the polarization direction of the laser field. Tunneling ionization projects this wavefunction into the continuum state, and there is an initial transverse offset $x_0$ for the tunneling electron wavepacket, as shown in Fig.~\ref{fig:figure1}b. According to the delay theorem of the Fourier transform, an offset in the coordinate space induces a linear phase in the momentum distribution, $\mathcal{F}[\psi(x-x_0)]=e^{-ix_0p_x}\mathcal{F}[\psi(x)]$. Consequently, the third term in Eq.~\eqref{phase} is written as $\beta(0;t_{i})-\beta(p_x;t_{i})=x_0 p_x$. This linear phase distribution leads to a transverse momentum shift $\Delta p_{xm}$ between the holographic fringes in the regions $p_x>0$ and $p_x<0$. We have the following relationship,
\begin{equation}\label{x0}
	x_0=\frac{1}{2}\Delta p_{xm} \cdot \Delta t,
\end{equation}
where $\Delta t=t_r-t_i$ is the excursion time (see Supplementary Note 2 for details of the derivation). Therefore, by analyzing the fringe shift, the phase distribution of the tunneling electron wavepacket and the initial transverse offset can be extracted. This offset depends on the molecular orbital, thereby providing a handle to identify the multiple-orbital contributions in molecular tunneling ionization.

\subsection*{Multiple-orbital contributions and the tunneling exit}

The lower panel of Fig.~\ref{fig:figure4}a presents the transverse momentum shift $\Delta p_{xm}$ of the holographic fringes between the regions $p_x>0$ and $p_x<0$ (see Supplementary Note 3 for extraction process), as extracted from the PMDs in Fig.~\ref{fig:figure3} (the alignment angle $\theta=45^\circ$). Here, the momentum shifts are extracted across a substantial range of longitudinal momentum $p_z$. It is shown that the magnitudes of the shifts for the HOMO, HOMO-1, and total orbital contributions exhibit a weak decreasing trend with increasing longitudinal momentum. With the classical trajectory method, we calculate the excursion time of near-forward rescattering electrons (the upper panel of Fig.~\ref{fig:figure4}a), and determine the transverse offsets $x_0$ of tunneling electron wavepackets using Eq.~\eqref{x0}, as presented in Fig.~\ref{fig:figure4}b. The results demonstrate notable stability with respect to $p_z$, with values of approximately 1.5 a.u. for HOMO and -0.4 a.u. for HOMO-1. For comparison, the dashed lines show the transverse offsets of the wavefunction for the HOMO and HOMO-1 at the longitudinal tunneling exit. Due to the continuity of the wavefunction, the transverse offsets of the wavefunction correspond to the transverse launching position of the tunneling electron wavepacket. The remarkable agreement between the offset extracted from the holographic fringes and that obtained from the wavefunction indicates that the tunneling transverse offset is retrievable with our holographic photoelectron spectroscopy.

The extracted transverse offset from the total orbital contribution lies between the results for HOMO and HOMO-1. It indicates the significant contribution of HOMO-1 to the tunneling ionization of N$_2$. To compare with the experimental results, we extract the transverse offset from the PMD, accounting for the alignment distribution $<\cos^2\theta>=0.6$ (see Methods). The results (filled circles) agree excellently with those from the experimental data (red solid rectangles), thereby convincingly confirming the validity and accuracy of our haCC method for molecular tunneling ionization. We should mention that in previous studies, the asymmetry of the holographic fringes has been theoretically investigated with the single-active-electron model and the classical trajectory method. However, the experimental result was only reproducible with an elongated internuclear distance~\cite{Holography-Meckel2014,PRL2016LiuMM}, or by adjusting a free parameter to match the experimental data~\cite{PRL2021holography}. In our method, the electronic structure and the multiple-orbital contributions are correctly described; therefore, the experimental data are quantitatively reproduced.

\begin{figure}
	\centering
	\includegraphics[width=0.7\textwidth]{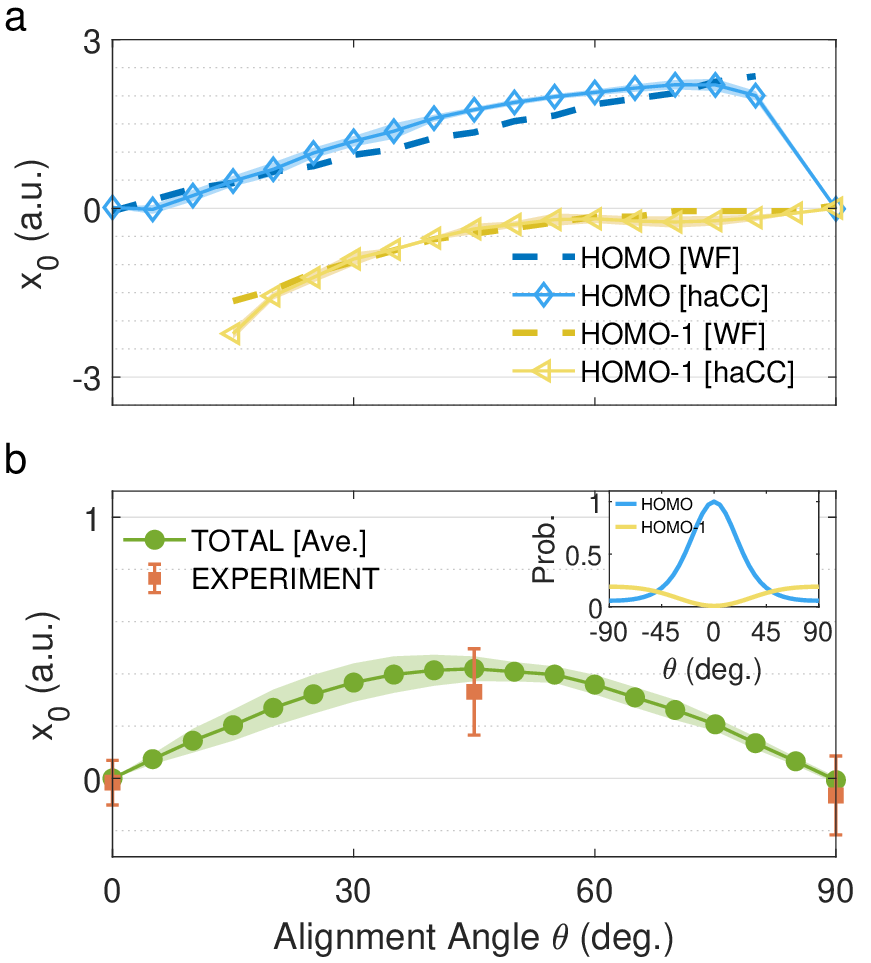} 
	\caption{{\bf Alignment-angle dependence of the transverse offset $\bf x_0$ of tunneling exit.} {\bf a}, The blue and yellow dashed curves represent the results determined from the wavefunction of the HOMO and HOMO-1. The symbols indicate the results extracted from the PMDs obtained with haCC calculations. {\bf b}, The results extracted from the PMDs include both contributions of HOMO and HOMO-1. The full squares are the experimental results. The error bars result from the fitting errors of $\Delta p_{xm}$ and the standard deviation of the mean of different longitudinal momenta $p_z$ for each alignment angle. The inset shows the ionization probabilities of HOMO and HOMO-1 orbitals, which have been normalized to the maximum of HOMO orbital ionization probability.
    }
	\label{fig:figure5} 
\end{figure}

We further retrieve the transverse offset of the tunneling electron wavepacket as a function of the alignment angle from the calculated PMDs, as shown in Fig.~\ref{fig:figure5}a. The molecular alignment angle-dependent photoelectron transverse momentum distribution is given in Supplementary Note 4. Obviously, the angular dependence of the transverse offset is related to the shape of the molecular orbital. For HOMO, the transverse offset is zero at $\theta=0^\circ$ and $90^\circ$, and reaches the maximum around $\theta=80^\circ$. For HOMO-1, the offset is negative and approaches zero with increasing alignment angle. These results agree well with the transverse offset of the wavefunctions for HOMO and HOMO-1 at the longitudinal tunneling exit (dashed lines). It indicates that the alignment angle dependence of the tunneling offset records the spatial characteristics of the corresponding orbitals.

The transverse offsets extracted from the theoretical PMDs including contributions of both orbitals and with the degree of alignment considered, are presented by the green solid circles in Fig.~\ref{fig:figure5}b. It is different from that determined by the HOMO orbital alone, indicating significant contribution of HOMO-1. In fact, the contribution from HOMO-1 is nearly equal to that from HOMO at $\theta=45^\circ$, and dominates HOMO at larger angles (the inset in Fig.~\ref{fig:figure5}b). The experimental data (red solid squares) locate well along the theoretical results. At $\theta=45^\circ$, experiment indicates an initial transverse offset of the tunneling electron wavepacket of $17.4\pm8.8$ pm. The transverse offset can be used to determine the contributions of different orbitals in molecular tunneling ionization. 

Understanding the role of multiple orbitals in strong-field molecular ionization processes has long been a key focus in ultrafast science \cite{Science2008HHG,Smirnova2009,science2012,Science2015migration,sciadv2018,PAD-PRL2007,PAD-PRL2010}. For instance, high harmonic spectroscopy has extensively explored how various orbitals contribute and how hole dynamics evolve in the ion \cite{Science2008HHG,Smirnova2009,Science2015migration}. In molecular high harmonic generation, multiple close-lying ionic states act as intermediates, leading to coherent multiple-orbital contributions. These contributions create interference patterns and spectral modulations due to the distinct amplitude, phase, and symmetry during the electron recombination process. In contrast, strong-field molecular ionization leaves the ion in orthogonal final states, preventing interference between the tunneling electron wavepacket from different channels, and resulting in mixed or entangled photoelectron spectra. While direct access to the electron wavepacket immediately after tunneling is challenging in high harmonic generation, strong-field ionization offers a way to isolate orbital contributions. Here, we demonstrate that the alignment angular dependence of the initial transverse offset for HOMO, HOMO-1, and the total orbital contribution is distinctly different, making it a sensitive probe of multiple-orbital effects in molecular tunneling ionization.

\section*{Discussion}

We have established a phase-sensitive, orbital-resolved description of molecular tunneling ionization within the framework of strong-field photoelectron holography. Based on this framework, we decoded the phase information embedded in the photoelectron hologram, providing picometer resolution of the transverse offset of the tunneling electron wavepacket. This offset is closely related to the molecular orbital shape, and, consequently, the alignment-angle-dependent offset provides structural information about the molecular orbital. Moreover, we demonstrated that the orbital-dependent transverse holographic offset provides a means of identifying multiple-orbital contributions from an ion-state-unresolved photoelectron spectrum, thereby circumventing the need for experimentally challenging ion-state-resolved coincidence measurements.

More generally, the phase information of the photoelectrons reflects intrinsic properties of the bound-state orbital and the tunneling dynamics. Looking forward, the approach developed here applies to a broad class of molecular systems where orbital geometry and tunneling asymmetry are essential. In particular, the sensitivity of holographic phase shifts to the spatial shape of the involved molecular orbitals suggests a natural connection to chiral strong-field phenomena~\cite{PRX2021Chiral,PRX2024Chiral,Science2017Chiral}, where such asymmetries are intrinsic. Our work thus provides a robust foundation for phase-resolved studies of tunneling dynamics in increasingly complex molecular systems.





\clearpage

\section*{Materials and methods}

\subsection*{Experimental data}

The experimental data of the alignment-dependent photoelectron momentum distribution of the nitrogen molecule are taken from Ref.~\cite{Holography-Meckel2014}. In that experiment, a linearly polarized 60-fs, 800-nm pump pulse was used to induce non-adiabatic molecular alignment, with the degree of alignment estimated as $\langle \cos^2 \theta \rangle = 0.6$. A delayed 40-fs, 800-nm pulse with a peak intensity of $1.3 \times 10^{14}~\mathrm{W\,cm^{-2}}$ was used to ionize the nitrogen molecule, with the momentum distributions detected by the COLTRIMS (Cold Target Recoil Ion Momentum Spectroscopy) apparatus. 



\subsection*{First-principles numerical simulations}
The time-dependent electronic wave function of the molecular system is obtained by numerically solving the TDSE within the fixed-nuclei approximation. In the haCC method, the ansatz of the total wave function is expressed in the form
\begin{equation*}
|\Psi\rangle=|\mathcal{G}\rangle C_{\mathcal{G}}(t)+\sum_{i, \mathcal{I}} \mathcal{A}|i\rangle|\mathcal{I}\rangle C_{i, \mathcal{I}}(t),
\end{equation*}
where $|\mathcal{G}\rangle$ is the neutral ground state, $\mathcal{A}$ denotes the anti-symmetrization operator, and $|\mathcal{I}\rangle$ represents a set of singly charged ionic states. The single-electron basis $|i\rangle$ is chosen as a complete product basis comprising high-order polynomials within finite elements for the radial part and spherical harmonics for the angular part. The time-dependent coefficients in their respective basis, $C_{i, \mathcal{I}}(t)$ and $ C_{\mathcal{G}}(t)$, are determined by integrating the TDSE numerically. The methodology summarized here follows the approach described in detail in Ref.~\cite{Hacc-Armin2015,Hacc-Armin2024,scrinzi2022trecx}

The neutral and cationic states are computed with the multireference configuration interaction singles and doubles method implemented in a customized version of the COLUMBUS quantum chemistry package~\cite{lischka2011columbus}. An atom-centered, minimally augmented cc-pVTZ Gaussian basis set is employed to accurately represent the multicenter character of the molecular initial state and the residual ionic states. Thus, the bound-state manifold (both neutral and cationic) is well described by Gaussian functions, ensuring that the single-electron continuum basis ${|i\rangle}$ can be predominantly responsible for representing the outgoing photoelectron. Consequently, the angular momentum requirements of the single-center expansion remain comparable to those encountered in atomic single-ionization problems. For the radial component of the single-electron continuum basis, we use finite-element discrete-variable representations (FE-DVR) with 6th–10th order polynomials. The angular part is expanded in spherical harmonics up to 32 angular momenta. Convergence checks were performed to ensure that angle-integrated photoelectron spectra are accurate to within approximately $10\%$ with these parameters. The spatial region of interest is taken to be a spherical domain with a radius of 30 a.u. Within this simulation volume, 112 radial functions suffice to achieve the stated accuracy.

We focus on $\mathrm{N}_{2}$ at its equilibrium internuclear separation of 2.07 a.u. The first two ionic states are considered here, i.e.,  the ground-state cationic level $X^{2} \Sigma_{g}^+$ and the first excited cationic state $A^{2} \Pi_{u}$.  The computed ionization energies for these states are 15.35 eV and 16.84 eV, respectively, in good agreement with the experimental values of 15.58 eV and 17.00 eV.

A linearly polarized laser pulse with a central wavelength of 800 nm and a $\cos ^{8}$ envelope over a foot-to-foot duration of 10 optical cycles is employed. The peak intensities are chosen to be $1.5\times10^{14} ~\mathrm{W\,cm^{-2}}$. The molecular axis is aligned along the $z$-direction, and the laser polarization direction $\hat{p}$ is varied from parallel ( $\theta=0^{\circ}$ ) to perpendicular $\left(\theta=90^{\circ}\right)$ with respect to the molecular axis. The vector potential defining the laser field is given by
\begin{equation*}
A(t)=A_{0} \cos ^{8}\left(\frac{\pi t}{N_{c} T}\right) \sin (\omega t) \hat{p}, 
\end{equation*}
where $A_{0}$ is the amplitude of the vector potential, $T$ is the period corresponding to the 800 nm wavelength, and $N_{c}$ is the number of optical cycles of the pulse.

The external laser field is treated classically within the dipole approximation.  The wave function is discretized in a mixed gauge representation. Inside the region where bound-state dynamics dominate, the length gauge is used for the interaction Hamiltonian, ensuring a straightforward and well-conditioned representation of the neutral and ionic states. Outside this region, where the continuum electron is essentially free, a velocity gauge representation is employed.  Time propagation of the TDSE is carried out using a classical fourth-order Runge-Kutta algorithm. To prevent unphysical reflections from the boundary of the simulation volume, absorbing boundary conditions are imposed using the infinite-range exterior complex scaling (irECS) method.

Fully differential photoelectron spectra are computed using the t-SURFF~\cite{scrinzi2022trecx,tao2012photo}. Rather than projecting the entire wave function onto continuum eigenstates of the field-free Hamiltonian, which are only approximately known, the t-SURFF approach calculates the flux of probability density passing through a spherical boundary at a chosen radius $R_{c}$. Inside $R_{c}$,  the full potential and wave function are accurately represented. Beyond $R_{c}$, the continuum electron is propagated approximately using Volkov solutions. To eliminate spurious reflections or discontinuities, the potential is smoothly truncated to zero over a short interval before $R_{c}$. The rigorous convergence with respect to long-range Coulomb truncation is a formidable task. In order to keep the computational time affordable within the available computational resources, we restrict ourselves to a simulation volume of radius 30 a.u. that captures the essential multielectron dynamics.

The largest-scale calculations performed, employing the radial and angular grids described above, required approximately 42 days of runtime on a standard computational cluster equipped with 64 cores and 512 GB of memory.


\section*{Code availability}
The open-source tRecX code used for first-principles numerical simulations can be found in \url{ https://doi.org/10.17632/m9g2jc82sw.1}.

\section*{Data availability}
The data that support the findings of this study are openly available at \url{https://doi.org/10.5281/zenodo.17051370}. 

\vspace{1cm}
\noindent
Supplementary information accompanies the manuscript on the Light: Science \& Applications website.

\clearpage

\bibliography{refs} 

\bibliographystyle{naturemag}


\section*{Acknowledgements}
We thank Armin Scrinzi for helpful discussions on the haCC method, and we thank André Staudte for providing the experimental data. This work was supported by National Natural Science Foundation of China (Grants No. U25D8005, 12374264, 12434010, 12574378, 12204545, 12547144, 12274294, 12604428), National Key Research and Development Program of China (Grant No. 2023YFA1406800), and Basic Research Support Program of Huazhong University of Science and Technology (2024BRA002). The computing work in this paper is supported by the Public Service Platform of High Performance Computing provided by the Network and Computing Center of HUST. 

\section*{Author contributions}
Y.Z. and Y.L. conceived the idea. M.Y., Y.L. and L.L. performed the numerical analysis and calculations. All authors participated in the analysis and explanation of the data. M.Y., Y.L., L.L., M.H., and Y.Z. prepared the manuscript with input from all authors. P.L. and Y.Z. supervised the work.

\section*{Conflict of interest}
The authors declare no competing interests.

\clearpage


\end{document}